# Introduction of a PEC Boundary Inclined at Any Angle in the 2D FDTD Grid

Kenan Tekbaş, *Senior Member IEEE,* Jean-Pierre Bérenger, *Fellow IEEE*

***Abstract*— This paper extends to other inclinations our previous work on reflection from a 2D finite-difference time-domain (FDTD) conducting stair inclined at 45°. Both non-equal grid spacing stairs and equal grid spacing with multi-cell steps representation of stairs are considered. In each case, a modified Maxwell–Faraday update in cells adjacent to the stair removes the non-physical phase shift introduced by the stair in reflected fields, yielding perfect mirror behavior. The first approach can handle any inclination, while the second, which keeps equal grid spacing, is validated for the inclinations $\eta = \arctan(1/N)$, where $N$ is the number of cells in the steps.**

## I. INTRODUCTION

With the FDTD method, staircasing [1, 2, 3, 4] is commonly used to introduce oblique surfaces in the 2D TE Cartesian grid. Some properties of staircased planes inclined at 45° with respect to the coordinate axes were investigated theoretically in [1]. In [5], we showed that such a stair adds a non-physical phase shift to the reflected waves, which may be a drawback in some applications, and that this phase shift can be removed with a slightly modified Faraday update at the $H$ nodes of the cells adjacent to the stair. With the modified update, that was previously used in other contexts in [6, 7], the stair acts as a perfect mirror, no longer phase shift is present, nor shift in time for time domain applications.

Paper [5] was devoted to stairs inclined at 45°. In the present paper, we extend [5] to 2D stairs inclined by any angle with respect to the coordinates. Two methods are investigated. The first one is similar to the one in [6]. It consists in considering a stair whose steps are only one FDTD cell in size, as the stair at 45° in [5], but using FDTD space steps $\Delta x$ and $\Delta y$ of different sizes. This permits, at least in theory, to deal with any inclination of the stair. We performed experiments that show that with the modified Faraday update, the same as in [6], the phase shift can also be removed, as in the special case of inclination 45° where $\Delta x = \Delta y$ [5]. The second method to handle inclinations other than 45° consists of using staircase steps that span multiple FDTD cells in the x or y direction, rather than single cell steps, while keeping $\Delta x$ and $\Delta y$ equal. By introducing a PEC diagonal split-step within each step of the stair, instead of within each cell in the diagonal split-cell [7], and using the resulting modified Faraday law to update the magnetic field in the cells adjacent to the stair [6] and [8], any phase shift is removed, i.e. the stair behaves as a perfect mirror located on the diagonal PEC surface. This is the principal contribution of the paper.

As in [1] and [5], this paper only addresses the 2D case, mainly the TE case which is the most challenging. Section II is devoted to the case of stairs with arbitrary inclination using non-equal grid spacing. The advantages and drawbacks of this simple method are discussed. Section III introduces an equal-grid with two-cell staircase steps and presents the modified update equation resulting from the above-mentioned diagonal split-step method. Results of experiments and their interpretation show that using a diagonal split-step within the steps, the reflection can be viewed as produced by the diagonal PEC. Section IV extends the method to stairs composed of $N$-cell steps and Section V considers a descending stair. Section VI introduces a cell-merging scheme that allows the time step to be increased up to the CFL limit. In this paper, as previously in [5], the stair is considered as infinite. In our computations, the stair has a finite length, and its ends produce diffracted waves that involve singular fields [9]. The length of the stair and the location of the observation nodes were chosen so that these waves do not mix with the reflected wave at the observation nodes, i.e. only the wave reflected from the inclined faces of the stair is observed.

## II. THE STAIR WITH NON-EQUAL FDTD SPACE STEPS

Let us consider a 2D PEC stair in the TE case, as the one inclined at 45° in [5, Fig. 1], but in an FDTD grid with non-equal steps $\Delta x$ and $\Delta y$. Then the inclination of the PEC stair is $\eta = \arctan(\Delta y/\Delta x)$, with respect to the horizontal direction $x$ (Fig.1). The components of the field are $E_x$, $E_y$ and $H_z$. As with $\eta = 45°$ in [5, Fig.4(b)], in each cell adjacent to the stair, there is an $H_z$ node. These cells are filled with vacuum so that $H_z$ can be updated using the discretized Maxwell-Faraday law [5, 6, 7]

$$
\begin{aligned}
H_z^{n+\frac{1}{2}}(l,m) &= H_z^{n-\frac{1}{2}}(l,m) \\
&+ \frac{\Delta t}{\mu_0\, \Delta x\, \Delta y}\left[E_y^n\left(l-\frac{1}{2},m\right)\Delta y + E_x^n\left(l,m+\frac{1}{2}\right)\Delta x\right]
\end{aligned} \tag{1}
$$

Kenan Tekbas is with the Department of Electrical and Electronic Engineering, Amasya University, 05100 Amasya, Türkiye (e-mail: kenan.tekbas@amasya.edu.tr)

Jean-Pierre Bérenger is with JPB Consultant, 26400 Crest, France (e-mail: jpberenger@gmail.com)

with FDTD notations as in Fig. 1, and without the PEC material inside the cell. Let us now assume that the cells adjacent to the stair are split into two parts, one part filled with PEC material, and the remaining part with vacuum, as depicted in Fig. 1, where the inclination angle $\eta = 30°$ corresponds to $\Delta y/\Delta x = 0.5774$, for instance $\Delta x = 30$ cm and $\Delta y = 17.32$ cm. As in [5, 6], applying the Maxwell-Faraday law in the vacuum region of the area $\Delta x\,\Delta y\,/2$ yields the following update of $H_z(l,m)$

$$
\begin{aligned}
H_z^{n+\frac{1}{2}}(l,m) &= H_z^{n-\frac{1}{2}}(l,m) \\
&\quad + \frac{2\,\Delta t}{\mu_0\,\Delta x\,\Delta y}\left[E_y^n\left(l-\frac{1}{2},m\right)\Delta y + E_x^n\left(l,m+\frac{1}{2}\right)\Delta x\right]
\end{aligned} \tag{2}
$$

As with $\eta = 45°$ in [5], update (2) just differs from update (1) with the presence of the factor 2. With $\eta = 45°$, we showed in [5] that the factor 2 allows the spurious phase shift of the reflected wave to be removed. The FDTD experiments reported in the following show that this is true as well for any inclination $\eta$, i.e. any ratio of $\Delta y/\Delta x$.

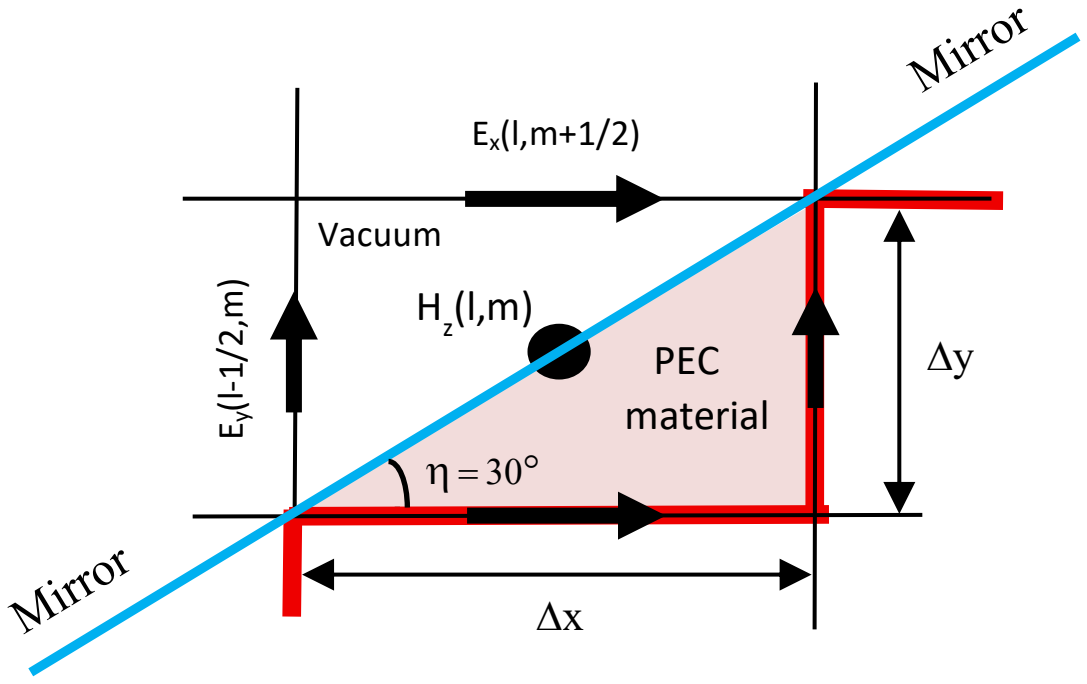

**Fig. 1.** One cell adjacent to the PEC stair in an FDTD grid with a ratio of steps $\Delta y/\Delta x$ such that the stair is inclined with $\eta = 30°$. The cell is either filled with vacuum for deriving equ. (1), or filled in part with vacuum and in part with a PEC material for deriving equ. (2).

Fig. 2 reports results of the FDTD experiments similar to the ones in [5], except that the inclination of the stair is not equal to 45°, it equals 30° in Fig. 2a and 60° in Fig. 2b. The space steps in the computations were $\Delta x = 30$ cm and either $\Delta y = 17.32$ cm for $\eta = 30°$ or $\Delta y = 51.96$ cm for $\eta = 60°$. The time steps were $\Delta t = 0.495$ ns with $\eta = 30°$ and $\Delta t = 0.857$ ns with $\eta = 60°$, both are close to the CFL condition in a vacuum. An incident Gaussian wave of magnitude $120\,\pi$ struck the stair, its width was the same for the two inclinations, it was equal to 7 ns, which is ten times the CFL condition when $\Delta x = \Delta y = 30$ cm. The incident wave, without the stair, and the sum of the incident and reflected waves, with the stair, were observed as in [5], at the $H_z(l,m)$ node in a cell adjacent to the stair (Fig. 1). To prevent the spurious reflections from the non-physical beginning of the stair, the node of observation was $300\,\Delta x$ away from the beginning of the stair for incidences $\theta = 10°$ and $60°$, and for incidence $\theta = 80°$, it was $2100\,\Delta x$ away with $\eta = 30°$ and $1500\,\Delta x$ away with $\eta = 60°$.

The incident wave, the reflected wave computed using (1), and the reflected wave computed using the modified Faraday update (2) are shown in Fig. 2. They show that using the standard update (1) the reflected pulse (red curves) is shifted in time with respect to the incident wave, as with inclination angle $\eta = 45°$ in [5]. Inversely, with update (2), the reflected waves (green curves) perfectly overlap the incident waves (blue curves), i.e. the shift in time is removed. We can also see that, as for the case when $\eta = 45°$ in [5], the shift is small when the propagation of the incident wave is close to the normal to the stair (small angle of incidence $\theta$), but it is large when the incidence tends to be grazing incidence (large $\theta$).

One can note that the Gaussian pulse is significantly distorted for incidence $\theta = 80°$. This is due to the FDTD dispersion, since with $\theta = 80°$ the observation node was far away from the beginning of the stair. But since the incident and reflected waves experience the same dispersion, the blue and green curves can overlap perfectly, which means that using (2) the phase shift is removed even at high incidence angles, as in [5].

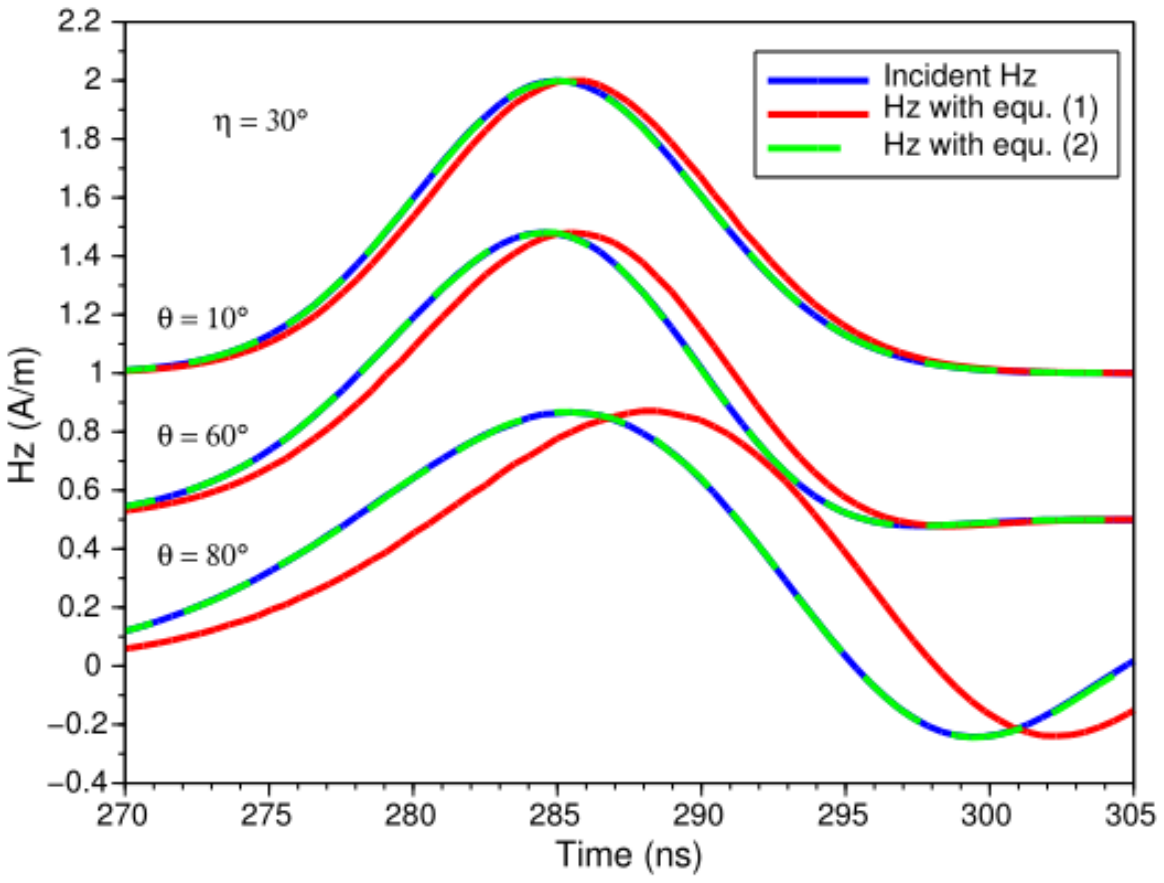

(a)

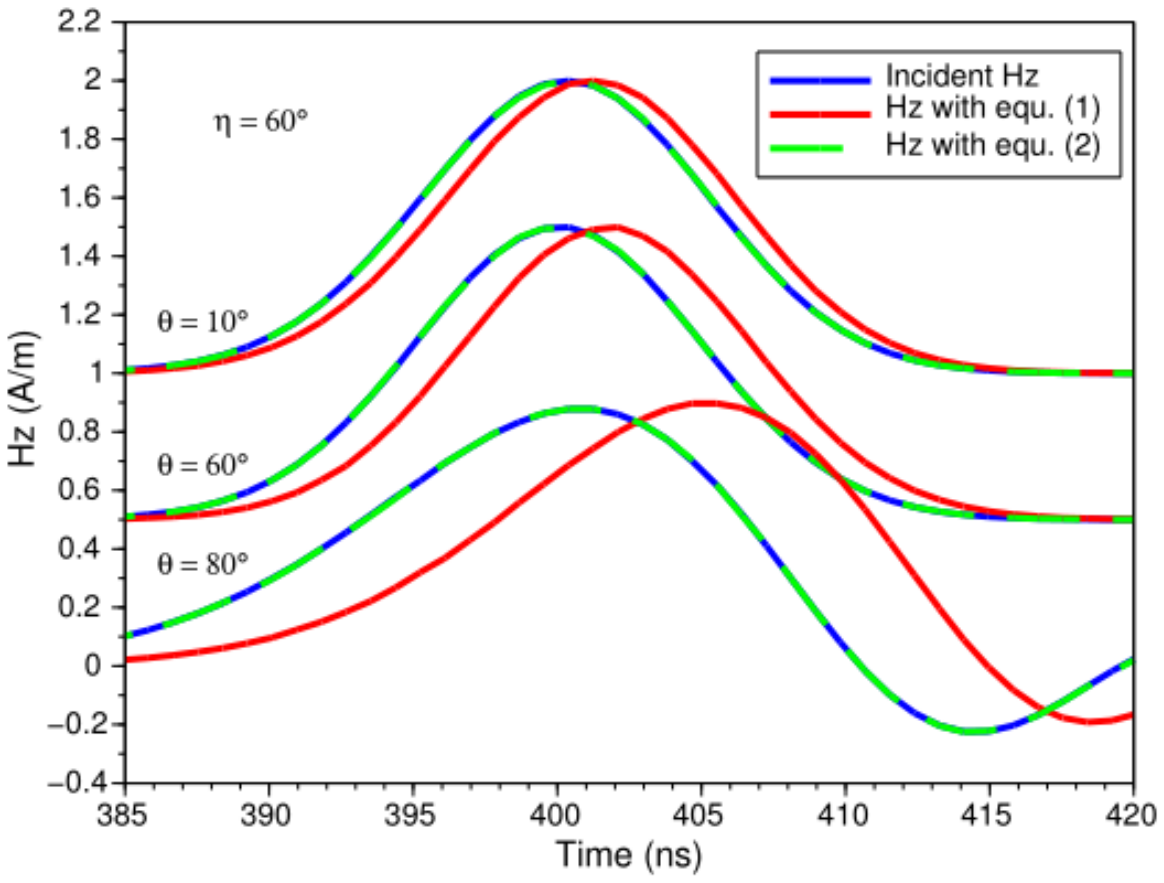

(b)

**Fig. 2.** For a stair inclined with a) $\eta = 30°$ and b) $\eta = 60°$, incident $H_z$, reflected $H_z$ with Maxwell-Faraday law (1), and reflected $H_z$ with Maxwell-Faraday law (2), for incidence angles $\theta = 10°, 60°, 80°$. The curves for $\theta = 60°$ are shifted upward by 0.5, and the ones for $\theta = 10°$ by 1.

Concerning the 2D TM case, things are also similar to the ones in the case of inclination $\eta = 45°$ [5, Fig. 2]. There are $E_z$ nodes lying on the noses of the steps of the stair where $E_z = 0$, as on any PEC surface. Consequently, at these nodes the reflected $E_z$ is opposite to the incident $E_z$, which means there is a phase shift of 180° in the reflected wave, but the shift is independent of frequency and incidence angle, so that the shape of time domain waves is preserved. There is no need for any modification of the FDTD update equations, as in [5], the stair acts as a perfect mirror situated on a line passing through the noses of the steps, as in [5, Fig. 2].

As a conclusion, stairs inclined at any angle $\eta$ can be implemented using space steps $\Delta x$ and $\Delta y$ such that $\tan(\eta) = \Delta y/\Delta x$. Then, using the Faraday law (2) to update $H_z$ in the cells adjacent to the stair, there is no phase shift at the reflection whatever may be the frequency and the incidence angle. Consequently, the time domain waves are not distorted, the stair acts as a perfect mirror located at the noses of the steps of the stair (blue line in Fig. 1), as in [5]. Nevertheless, there are limitations to the use of this method. Firstly, for inclinations that are either small or large, close to 0° or to 90°, one space step would be either quite small or quite large, which would result in a strongly anisotropic FDTD mesh with challenging consequences, as a quite small time step to satisfy the CFL condition if one space step is small, or limited frequency bandwidth if one space step is large. Secondly, even with reasonable ratios of space steps, in most applications the stair would be only part of the object in the FDTD grid, so that the grid required for modeling the staircase may be incompatible with the grid required for the rest of the object.

Nonetheless, the method can be applied to some problems where the FDTD domain is simple. Such examples are reported in [6] where one domain is a parallelepiped, and another one is composed of one cylinder situated between two parallelepipeds. A graded mesh is used in the latter case so as to approximate curved stairs to model the cylinder. In both cases, comparisons with other results of calculations and with experiments show that the accuracy is improved by about one order of magnitude using the Faraday law (2) instead of the standard discretization (1). No interpretation is provided in [6], but the large improvement of accuracy certainly results from the fact that using (2), the phase shift of the reflected wave is removed, or at least strongly reduced for the curved stairs. Concerning the stability of the scheme, it remains unchanged. No instabilities were observed, even for time steps approaching the CFL limit in free space, in agreement with [6].

## III. The Stair Composed of 2-Cell Steps

### *A. An Experiment with a PEC Diagonal Split-Step*

Let us consider one step of a stair composed of two cells, as represented in Fig. 3. The inclination of the stair is $\eta = 26.565°$. We performed calculations with this stair, as in the previous section or in [5], i.e. with a Gaussian incident plane wave, striking the stair at an incidence angle $\theta$. The FDTD space step was $\Delta = \Delta x = \Delta y = 30$ cm, the time step was $\Delta t = 0.7$ ns, and the Gaussian pulse was $T = 14$ ns in width.

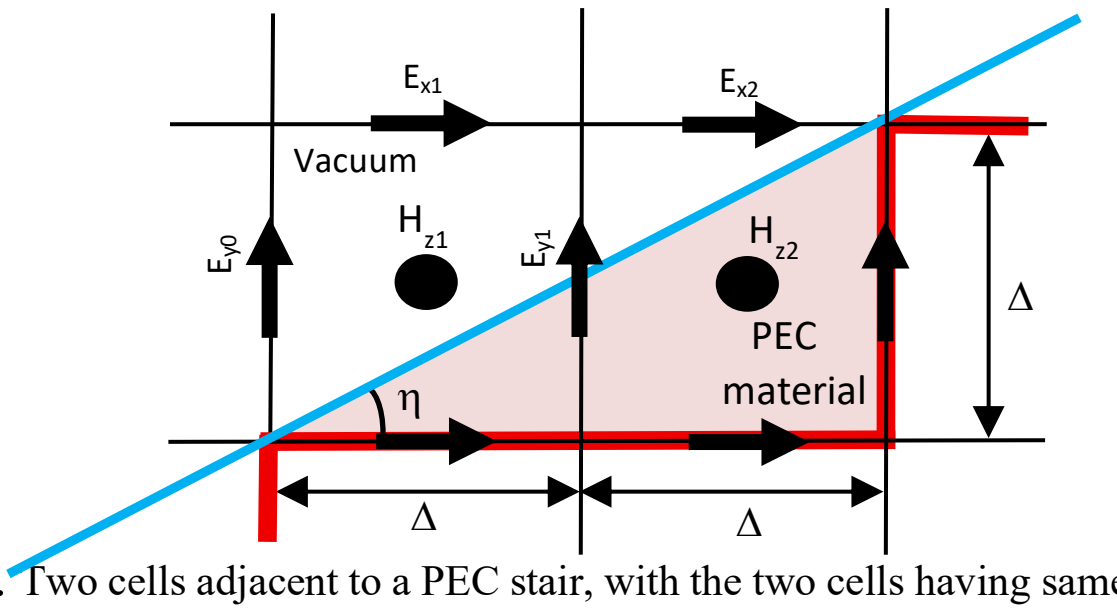

**Fig. 3.** Two cells adjacent to a PEC stair, with the two cells having same sizes, resulting in an inclined stair with an angle of $\eta = 26.565°$. The update equations of nodes $H_{z1}$ and $H_{z2}$ are derived assuming a diagonal split-step of the step, i.e. part of the step is filled with PEC material while the other part remains a vacuum, the two parts being separated with the blue line.

Assuming that the PEC material represented in Fig. 3 is absent, i.e. the two cells of the step are filled with vacuum, the updates of $H_{z1}$ and $H_{z2}$ are the standard updates corresponding to the discretized forms of the Faraday law in cells 1 and 2. They read

$$H_{z1}^{n+1/2} = H_{z1}^{n-1/2} + \frac{\Delta t}{\mu_0\,\Delta}\left[E_{y0}^{n} + E_{x1}^{n} - E_{y1}^{n}\right] \tag{3a}$$

$$H_{z2}^{n+1/2} = H_{z2}^{n-1/2} + \frac{\Delta t}{\mu_0\,\Delta}\left[E_{y1}^{n} + E_{x2}^{n}\right] \tag{3b}$$

Assuming now that the PEC material shown in Fig. 3 is present, one half of the step is filled with vacuum and the other half, below the blue line, with PEC material. We denote the disposal in Fig. 3 as the diagonal split-step, which can be viewed as a generalization of the diagonal split-cell introduced in [7]. By taking into account that the areas of the remaining parts of vacuum of the two cells are $A_1 = 3/4\ \Delta^2$ and $A_2 = \Delta^2/4$, respectively, the following discretised Faraday law are obtained

$$H_{z1}^{n+1/2} = H_{z1}^{n-1/2} + \frac{4\,\Delta t}{3\,\mu_0\,\Delta}\left[E_{y0}^{n} + E_{x1}^{n} - \frac{1}{2}E_{y1}^{n}\right] \tag{4a}$$

$$H_{z2}^{n+1/2} = H_{z2}^{n-1/2} + \frac{4\,\Delta t}{\mu_0\,\Delta}\left[\frac{1}{2}E_{y1}^{n} + E_{x2}^{n}\right] \tag{4b}$$

It is assumed, as with the locally conformal method [8], that node $H_{z2}$ is located at the center of cell 2, although this location is inside the PEC material. In consequence, the electric components $E_{x2}$ and $E_{y1}$ can be updated using $H_{z2}$ in their FDTD standard update equations.

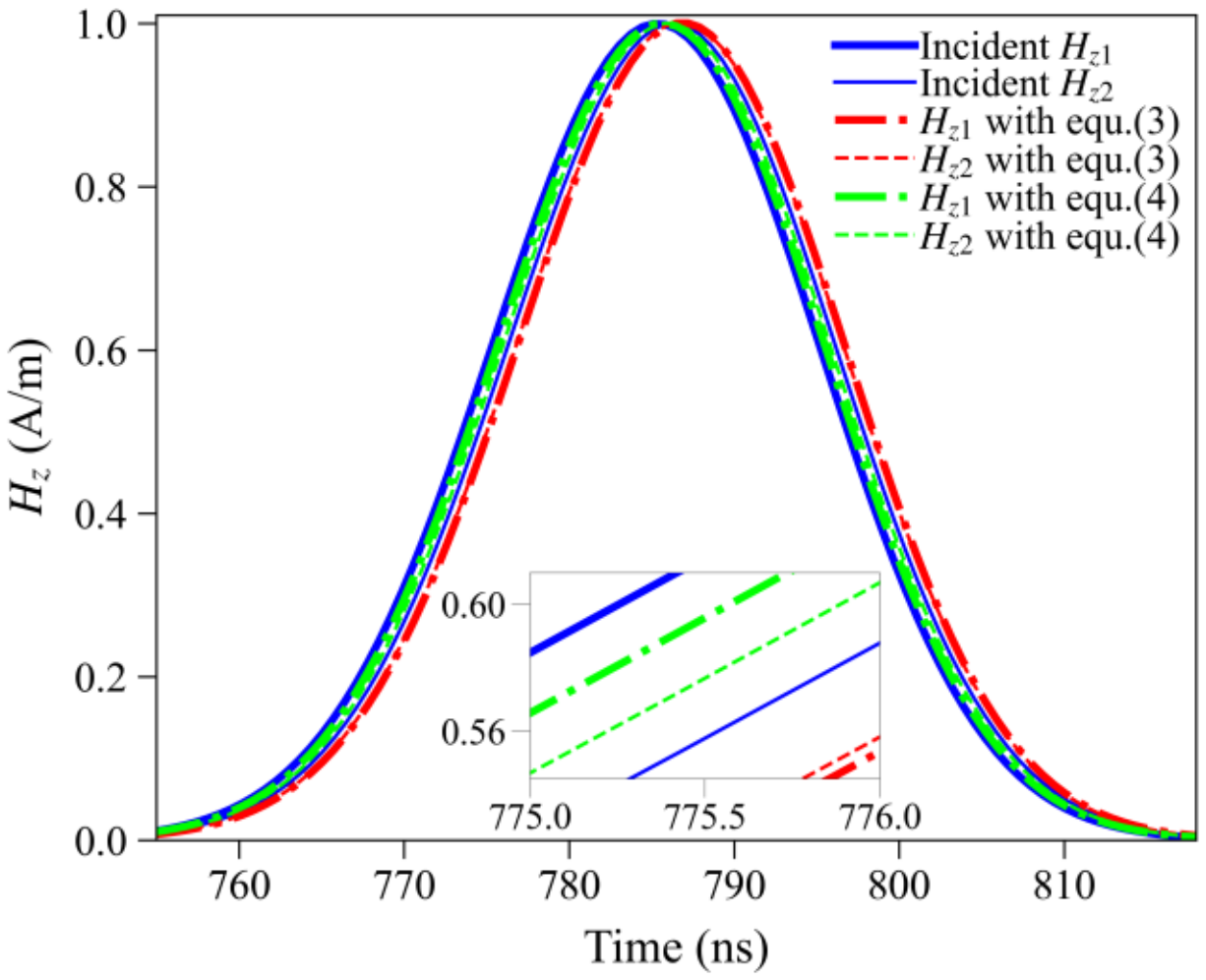

**Fig. 4.** Incident and reflected $H_z$ fields for the 2-cell stair in Fig. 3 with incidence $\theta = 45°$. The entire pulse is shown over a 50-ns window and the inset shows a 1-ns zoom, from 775 to 776 ns. Inversely to the cases in Fig. 2 and in [5], as it is clearly visible in the inset, the reflected fields (in green) computed with the modified update (4) do not overlap with the incident waves (in blue).

As in section II or in [5], we performed three calculations, the first one without the stair to obtain the incident fields at $H_{z1}$ and $H_{z2}$ nodes, the second one with the stair without the diagonal split-step using updates (3), and the third one with the diagonal split-step and updates (4). In each calculation, we recorded $H_z$ at nodes $H_{z1}$ and $H_{z2}$. The reflected $H_z$ using either

(3) or (4) at the two nodes were computed by subtracting the incident field from the recorded field in the second and third calculations, as in [1, 5]. The results are plotted in Fig. 4 for incidence $\theta = 45°$. They are shown in a 50 ns window so that the entire pulse is visible, together with a 1 ns inset providing a zoomed view. It appears, especially in the inset, that using the modified update (4), the resulting curves of the reflected waves at $H_{z1}$ and $H_{z2}$, in green, do not overlap the blue curves of the incident wave, inversely to the cases in section II or in the experiments reported in [5]. Moreover, in the inset it clearly appears that using (4) the reflected field at $H_{z1}$, in green, is late w.r. to the incident field, in blue. And inversely, the reflected field at $H_{z2}$ is ahead w.r. to the incident field. In addition, the absolute values of the shifts in time of the reflected fields are equal, both equal 0.316 ns. Similar observations were made with other incidences, for instance, for $\theta = 10°$ and 80° the shifts equal 0.440 ns and 0.078 ns, respectively.

### *B. Interpretation of the Experiment: The Reflection is Produced by the PEC Diagonal Split-Step*

The fact that the reflected $H_z$ computed at nodes $H_{z1}$ and $H_{z2}$, located at the center of their respective cells, are either late or ahead with respect to the incident fields (Fig. 4), strongly suggests that the reflections are not produced at these FDTD nodes, but rather elsewhere, may be on the diagonal PEC surface represented in Fig. 3, which is either below or above nodes $H_{z1}$ and $H_{z2}$. Consequently, in this sub-section we will assume that the reflections are produced by the diagonal PEC surface, and in sub-section III-C we will show through an experiment that the assumption we made is correct.

Let us consider Fig. 5 where an incident plane wave strikes the first cell of the step in Fig. 3. In the first calculation, without stair, the blue ray, denoted as ray0, arrives at $H_{z1}$ node, where it is recorded [1, 5]. In the second calculation, with the stair and update (3), no ray is represented in Fig. 5, this calculation is not essential in this sub-section. In the third calculation, with the stair and using the modified Faraday law (4), two rays are represented, in green, both assumed as reflected by the diagonal PEC, ray1 passes at point *C*, ray2 at node $H_{z1}$. Since $H_{z1}$ and *C* belong to the plane $\pi$ (dashed line) perpendicular to the propagation of the reflected waves, the phases of the two rays are identical at $H_{z1}$ and *C*, and equal to the phase of any other reflected ray crossing that plane. This means that the paths of ray1 up to *C* and of ray2 up to node $H_{z1}$, from any reference plane perpendicular to the incident rays, are identical, rigorously.

One can note that the paths of ray1 and ray2 to arrive at *C* and $H_{z1}$ are longer than the blue path of ray0 to arrive at $H_{z1}$. Let us denote the common extra path of ray1 and ray2 as $\delta_{path}$ and let us compute it for ray1, where from Fig. 5, it equals $AB + BC$. Using Fig. 5, we have

$$\delta_{path} = \delta_1 \, (-sin\beta + \cos\varphi) \tag{5}$$

where $\delta_1$ is the vertical distance $D–B = \Delta/4$, $\beta$ is the angle formed by the direction of the incident wave and the $x$ axis, and $\varphi$ is the angle in the triangle *BCD*. It can be seen using Fig. 5 that the following relationships hold

$$\beta = \theta + \eta - \pi/2 \tag{6a}$$

$$\varphi = \theta - \eta \tag{6b}$$

Substituting (6) into (5), the extra path becomes

$$\delta_{path} = \delta_1 \, [sin(\pi/2 - \theta - \eta) + cos(\theta - \eta)]$$

which results, after some manipulations of the sine and cosine functions, in

$$\delta_{path} = 2 \, \delta_1 \; cos\eta \; cos\theta \tag{7}$$

Note that when $\theta > \pi/2 - \eta$, or equivalently $\beta > 0$, point *A* is to the right of *BD*, so that the extra path is $BC - AB$. Even in that case, (7) is valid since $\sin \beta > 0$ in (5), especially as $\theta$ is approaching 90°, the extra path $\delta_{path}$ vanishes. Note that the common extra path can also be computed using ray2, an intermediate step being

$$\delta_{path} = \delta_1 \, cos\eta \, \frac{[1-\sin(\theta-\eta+\beta)]}{cos\theta} \tag{8}$$

which, by using (6a), also reduces to (7). This confirms that all the reflected rays of the incident beam are synchronized in any plane perpendicular to the propagation of the reflected beam, as the light rays reflected from an optical mirror, i.e. all the rays experience the same extra path (7).

Concerning the second cell of the step in Fig. 3, the situation is the reverse to that in cell 1. Ray2, which is recorded in memory $H_{z2}$ in calculation with the stair, is early by an equivalent extra path $AB + BC$ w.r. with ray0 recorded also in memory $H_{z2}$, but in calculation without stair. This again yields extra path (7), with just $\delta_1$ replaced with $\delta_2 = - \delta_1$.

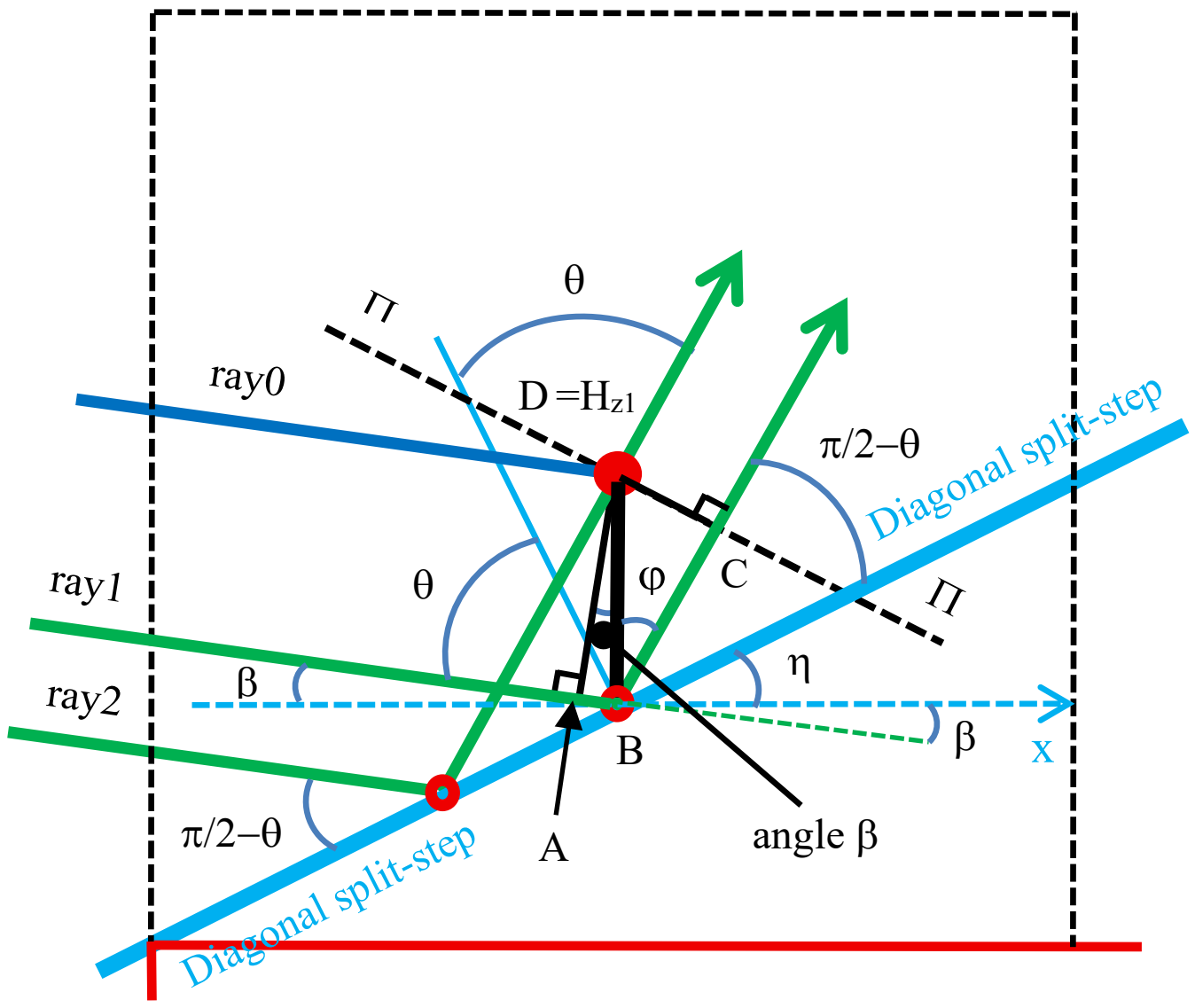

**Fig. 5**. In the left cell (cell 1) of the 2-cell step in Fig. 3, reflection geometry showing the path of the incident wave (ray 0) recorded at $H_{z1}$ in the absence of stair, and the paths of two rays propagating towards point C (ray1) and towards node $H_{z1}$ (ray2). Assuming that the diagonal split-step is a perfect mirror, the phases of the reflected rays are identical in the plane $\pi$ perpendicular to the reflected rays, and thus at node $H_{z1}$ and at point *C*.

As a summary, assuming that the reflections occur from the diagonal PEC, the incident rays should experience extra paths (positive or negative) that will shift on time the $H_z$ field recorded at $H_{z1}$ or $H_{z2}$ nodes, w.r. to $H_z$ recorded without stair.

Do these shifts correspond to the shifts observed in Fig. 4? In the following sub-section III-C, an experiment shows that the answer is yes.

### *C. Experiment with the Extra Path*

In the following we show by means of an experiment that the assumption that the reflection is produced by the diagonal PEC split-step is correct. More specifically, the experiment shows that the shift on time of the reflected $H_z$ with respect to the incident $H_z$, observed at $H_{z1}$ and $H_{z2}$ nodes in Fig. 4, corresponds exactly to the time of propagation over the extra path (7). This proves that the reflection is produced by the PEC diagonal split-step, or at least that it is as if it were produced by it.

The experiment reported in Fig. 6 is the same as the one in Fig. 4, but before plotting the incident fields recorded at $H_{z1}$ and $H_{z2}$ they are shifted in time with the delays corresponding to the propagation over the extra path (7), where $\delta_1 > 0$ for $H_{z1}$ and $\delta_1 < 0$ for $H_{z2}$. Fig. 6, and especially its inset, shows a perfect overlap of the reflected fields, in green, with the incident fields, in blue. In other words, when the incident and reflected waves are phased to exactly compensate for the extra paths, the curves of the reflected fields perfectly overlap with the curves of the incident waves. This means that the reflections of the incident rays are produced by the PEC diagonal split-step

We can also note that the shape of the pulse is preserved at the reflection, the mirror does not generate any phase shift, inversely to the case of a stair updated with the standard Faraday law [1, 5]. The diagonal PEC is a perfect mirror, as in the cases of section II or in [5].

As a conclusion to this sub-section, the experiment reported in Fig 6, and many others we have performed, show that the reflection of incident waves from a stair composed of 2-cell steps and updated using (4) is that of a perfect mirror situated on the noses of the steps (the diagonal blue line represented in Figs. 3 and 5). This is the case with a stair inclined at 45° in [5], and with a stair with non-equal cells in section II. This will also be the case of stairs composed of *N*-cell steps for any values of $N$, that are generalizations of the 2-cell steps.

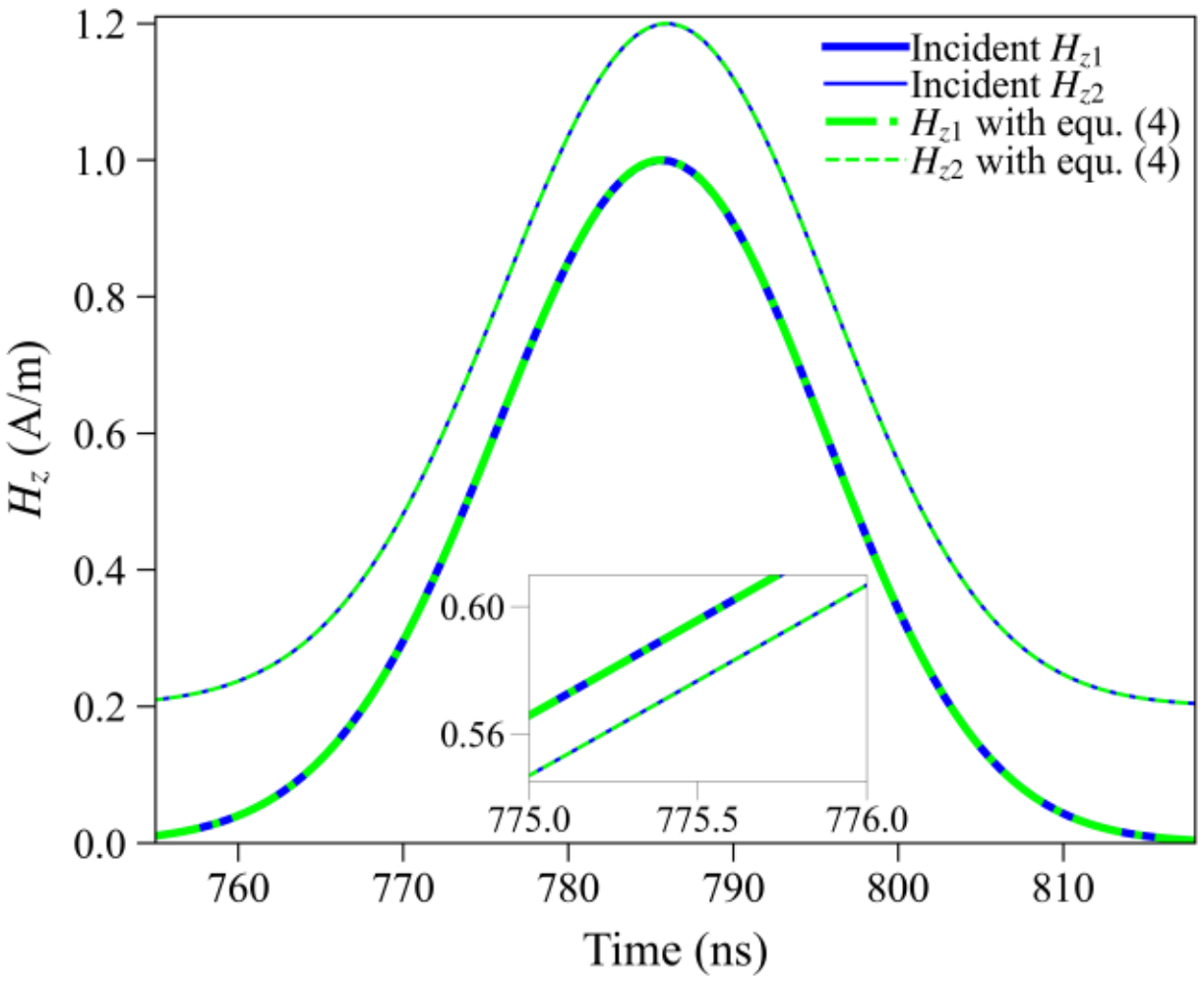

**Fig. 6.** The same experiment as in Fig. 4, but after applying, to the incident fields, the extra time corrections corresponding to the extra paths given by eq. (7). The corrected incident fields (blue) overlap perfectly with the reflected fields (green), even in the strongly zoomed inset. Such results confirm a perfect mirror response, with reflection occurring on the diagonal PEC surface rather than at the FDTD node locations, and without any phase shift at the reflection. To better distinguish the curves, the incident and reflected waveforms at $H_{z2}$ are shifted upward by 0.2 A/m (no shift is applied within the inset).

## IV. GENERALIZATION TO *N*-CELL STEPS

A generalization of the 2-cell steps stair in section III is a stair composed of *N*-cell steps, where each step has $N$ horizontal cells as represented in Fig.7 (a). In this case, the inclination angle of the stair is given by $\eta = \arctan(1/N)$. Such a stair allows the modeling of smaller inclinations as $N$ increases. For example, a 3:1 ratio yields an angle $\eta = 18.435°$, while a 10:1 ratio gives $\eta = 5.711°$.

### *A. General Form of the FDTD Update Equation*

In the $N$ cells of a step, the $N$ components $H_{zn}$ will be updated using the discretized Faraday law in the partial cells filled with vacuum. However, as it appears in Fig. 7, in the right part of the step, half of the $H_{zn}$ nodes are located within the PEC material (if $N$ is even, $(N\text{-}1)/2$ if $N$ is odd). As in [8] and in section III with $N=2$, we assume that the $H_{zn}$ nodes remain at the center of their cells. This does not modify the update equation of $H_{zn}$, nor the updated value of $H_{zn}$. Similarly, we assume that the locations of the $E_y$ nodes that are below the diagonal split-step line are unchanged. With such a disposal, the updates of components $E_{xn}$ and $E_{yn}$ can be performed using the standard update equations of these components, i.e. the same update as in any vacuum part of the FDTD domain.

Let's now apply Faraday's law to the vacuum parts of the $N$ cells of the step. Using the lengths and areas shown in Fig. 7b, this leads to $N$ FDTD update equations for the $N$ $H_{zn}$ of the considered step. All the update equations are of the same general form, which reads for $H_{zn}$ in the $n^{th}$ cell

$$
\begin{aligned}
H_{zn}^{n+1/2} = H_{zn}^{n-1/2} + \frac{\Delta t}{A_n \mu_0 \, \Delta} \big[ & E_{xn}^{n} \\
& + \, C_{(n-1)} \, E_{y(n-1)}^{n} - \, C_n E_{yn}^{n} \big]
\end{aligned}
\tag{9a}
$$

where

$$
C_n = 1 - \frac{n}{N} \tag{9b}
$$

$$
A_n = C_{n-1} - \frac{1}{2N} \tag{9c}
$$

and $n = \{1, \ldots.., N\}$. Coefficients $A$ and $C$ are dimensionless coefficients proportional to the areas and lengths indicated in Fig. 7. Note that (9) holds as a special case the 2-cell steps in section III. When $N = 2$, for the first cell ($n = 1$) we obtain $C_0 = 1$, $C_1 = 1/2$ and $A_1 = 3/4$. Substituting these coefficients into (9a) yields the same equation as that for $H_{z1}$ in (4a). For the second cell ($n = 2$), we obtain $C_1 = 1/2$, $C_2 = 0$, and $A_2 = 1/4$. This leads to the same equation as that for $H_{z2}$ in (4b). Equation (9) also holds as a special case the 1-cell steps used in [5] since when $N = 1$, (9b) and (9c) give $C_0 = 1$, $C_1 = 0$, and $A_1 = 1/2$. One can also notice that (9b) always gives $C_0 = 1$ for the left side of the first cell and $C_N = 0$ for the right side of last cell for $N$ cell.

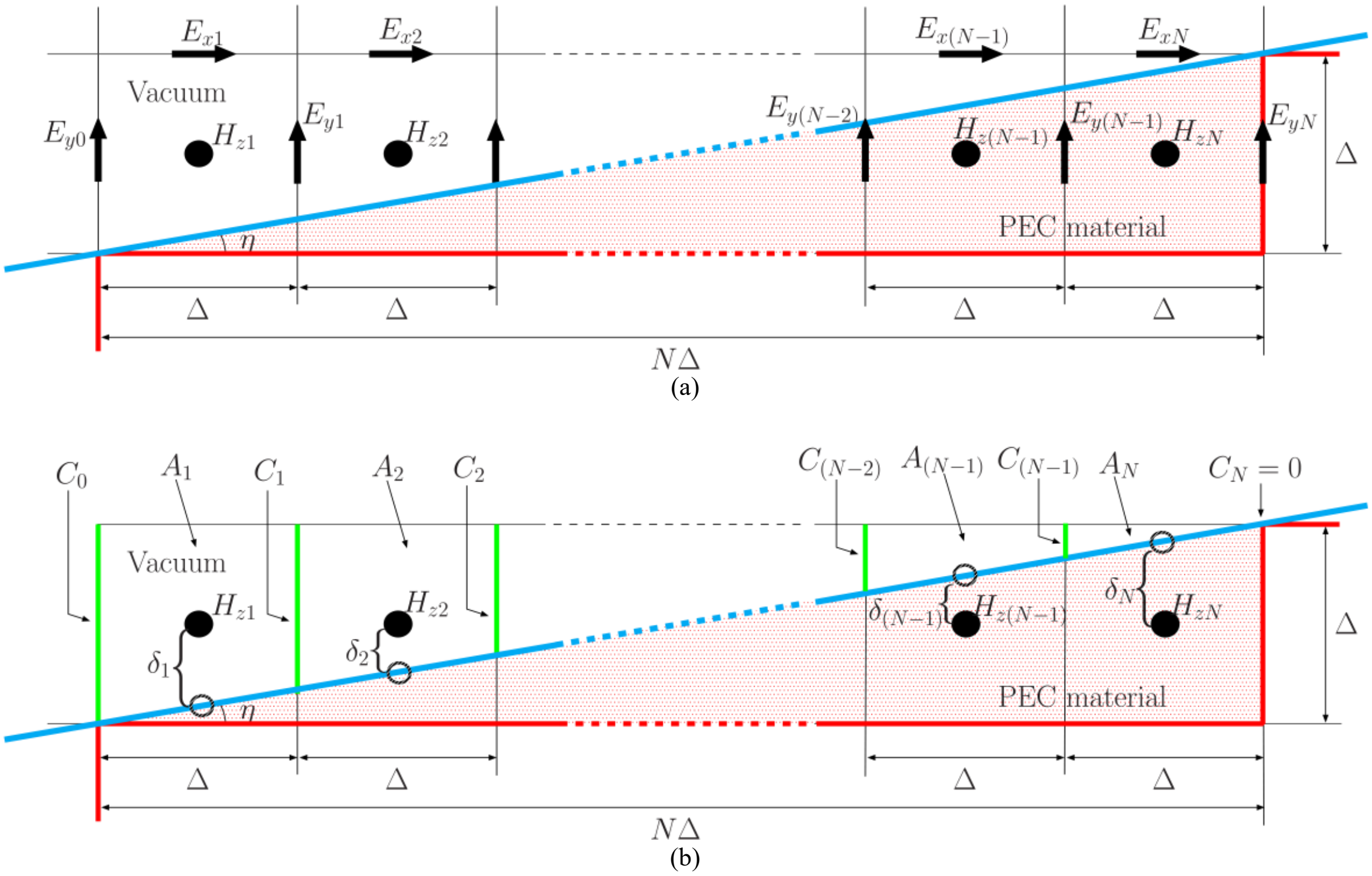

**Fig. 7.** *N*-cell configuration a) The bottom $E_x$ components tangential to the PEC stair are set to zero. The upper $E_x$ components are located entirely in vacuum. The other component, $E_y$ is located in vacuum on the left side of the first cell, partially cut in the intermediate cells, and located on the PEC surface on the right side of the last cell. Meanwhile, the cells with a $H_z$ node inside are partially filled with vacuum and PEC, and the $H_z$ components are assumed uniform in the vacuum part of their cells. b) The length $C_n$ and area $A_n$ variations in each cell are to be used in the application of Faraday's law, and vertical length $\delta_n$ between $H_z$ node at the center of the cell and the PEC surface.

## *B. Extra Path for the N-Cell Case*

Let us revisit the extra path length introduced in section III. In Fig. 5, the extra path is the difference between the lengths of the paths of the incident ray0 and the reflected ray2 to arrive up to the plane $\pi$ perpendicular to the reflection direction, where all the reflected waves have the same phase. The same extra path calculation as with the 2-cell steps can be done for all the $H_{zn}$ nodes of an *N*-cell step. For cell $n$, this results in the following extra path $\delta_{path,n}$

$$\delta_{path,n} = 2\, \delta_n cos\eta\, cos\theta \tag{10}$$

where $\delta_n$ is the vertical distance between the diagonal split-step and node $H_{zn}$. It can easily be shown that

$$\delta_n = \frac{\Delta(N - 2n + 1)}{2N} \tag{11}$$

Note that the extra path is positive on the left-hand side of the step and negative on the right-hand side for $n > N/2$. It equals zero at the midpoint of the step if $N$ is odd.

## *C. An Experiment with 10-Cell Steps*

The incident plane wave was a Gaussian pulse with a width of 14.0 ns. The FDTD steps were $\Delta$=30 cm and $\Delta t$=0.41 ns, corresponding to a CFL stability factor of 0.58 (see Section IV-D). The observation node was placed at a distance of 500 $\Delta$ along the *x*-direction from the beginning of the stair.

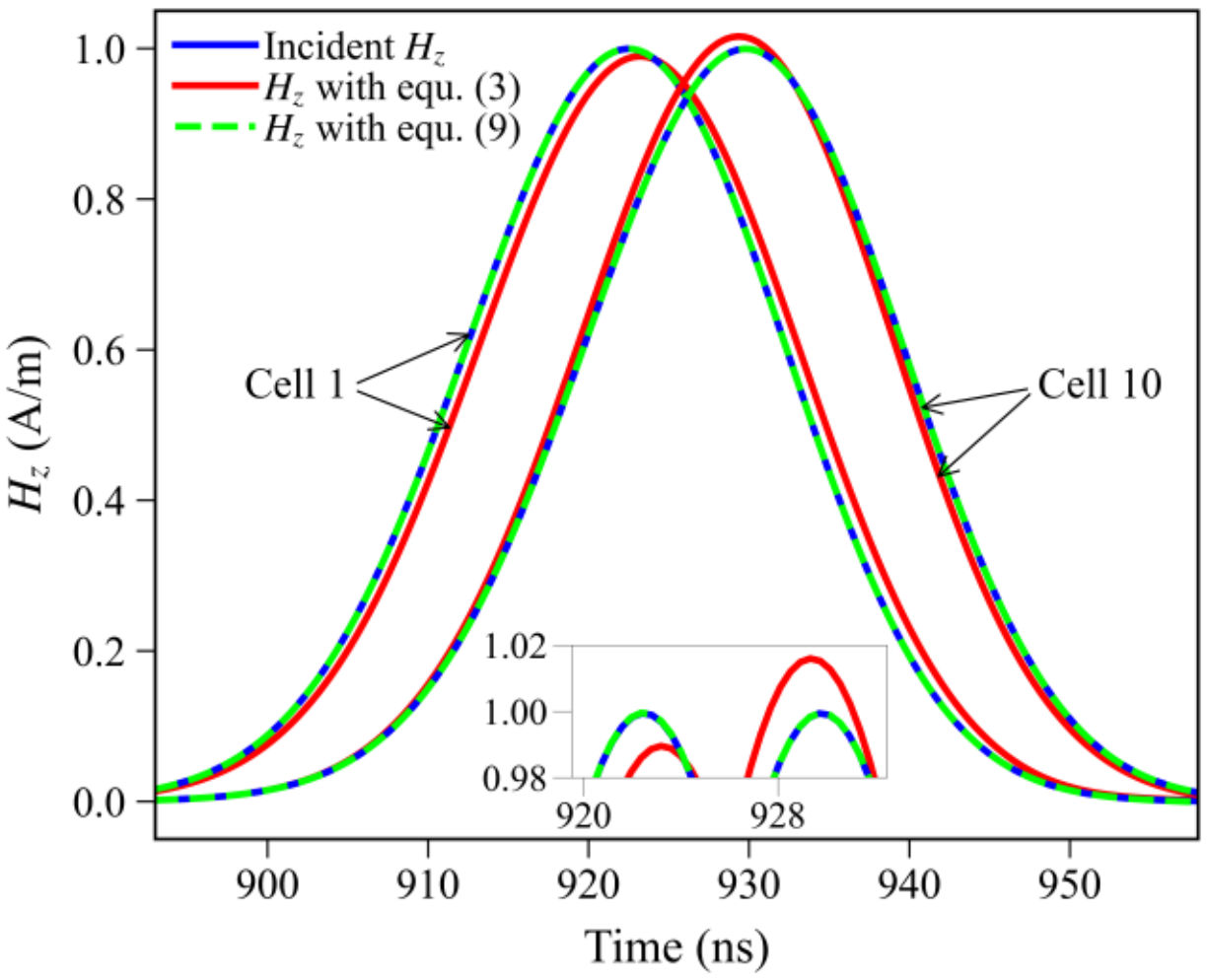

**Fig. 8.** The results with 10-cell steps case and incidence $\theta = 60°$. The red reflected fields were computed with (3) generalized to 10-cell steps. The shift in time corresponding to the extra path (10) was applied to the incident $H_z$. In each cell this one perfectly overlaps with the reflected $H_z$. The inset shows a zoomed view of the pulse peaks. The time step was 0.41 ns.

Fig. 8 compares the results of three calculations, as in sections II and III: 1/without stair to record the incident wave at the 10 $H_{zn}$ nodes, 2/with the stair and with standard update of $H_{zn}$, i.e. equ. (3) generalized to 10 cells (obtained from (9a) with $N$=10, $C_n = 1$ for $n < N$, $C_N = 0$ and $A_n = 1$ for all $n$), 3/ with the stair and update of the 10 $H_{zn}$ using (9). With update (9) and shifts of the incident waves with the times corresponding to the propagations over the extra paths (10), the reflected waves in cells 1 and 10, and in any other cell not represented in Fig. 8, perfectly overlap with the incident waves, as in Figs. 2 and 6. This proves that with 10-cell steps, using (9) the reflections are produced by the diagonal split-step, and the reflected waves do not suffer from any phase shift, in other words the stair behaves as a perfect mirror. In contrast, using the standard update, the reflected waves, in red, depart from the incident fields, as in our previous experiments (Figs. 2 and 4). In addition, with the standard update the reflected waves present another discrepancy we have not mentioned previously. The stair time-shift is accompanied by a deviation in peak $H_z$, starting from 0.991 A/m in Cell 1, reaching values near 1.00 A/m in the middle cells (Cell 5: 0.999 A/m, Cell 6: 1.003 A/m), and gradually increasing toward the later cells up to 1.016 A/m in Cell 10, while the $H_z$ with (9) remains constant at 1.00 A/m. Actually, a deviation of the peak value is also present with the 2-cell step, but it is smaller. A possible interpretation of the deviation is that it is due to reflections from the ends of the steps.

As a summary, the solution using the standard Faraday law (3), or its trivial generalization to $N$-cell steps, may present three discrepancies 1/ a shift on time as in Figs. 4 and 8, 2/ a possible distortion of the reflected wave that may occur if the phase shift is not proportional to frequency, and 3/ a third effect, the above deviation of the peak magnitude of the reflected waves. As observed in Figs. 6 and 8, and with other experiments we performed, these spurious effects are removed using the modified Faraday law (4) or (9), or at least are not visible in the results, since we did not prove analytically that they are rigorously removed, as we did in the special case in [5].

### *D. Stability Condition*

From (9b)-(9c) and Fig. 7, the smallest vacuum area in a step is that of the last cell, $A_N = 1/(2N)$, so that the coefficient of the $H_z$ update in this cell is $2N$ times larger than in a standard cell. As in [8], the maximum stable time step is governed by this cell, and it decreases as $N$ increases. For the experiment reported in Fig. 8, the time step was determined empirically: the limit of stability was with $\Delta t$ = 0.58 CFL. This behavior was also reported in [10], where the time step was reduced by half to maintain numerical stability. Such time-step restrictions may be a serious drawback when the number of cells $N$ is large. For this reason, we developed a method that removes the time-step restriction by merging the small cells with their neighboring cells. The idea originates from the contour-path modeling of curved surfaces in [11], and the resulting method is close to the enlarged cell technique [12]. This method is described in Section VI.

## V. AN EXPERIMENT WITH DESCENDING STAIR

In section IV, the incident wave propagates to the right (Fig. 7), with an incidence angle $\theta = 60°$. For a given step of the stair, numbered as step $s$, the next step, $s$+1, is higher with space step $\Delta$ in $y$ direction. This case, denoted as the ascending stair, is depicted in part a) of Fig. 9. Inversely, assume that the incident wave propagates to the left, as in part b) of Fig. 9, with the same incidence angle $\theta = 60°$. Then, the step located after step $s$ is step $s$-1, which is lower than step $s$ in $y$ direction. We denote this case as the descending stair.

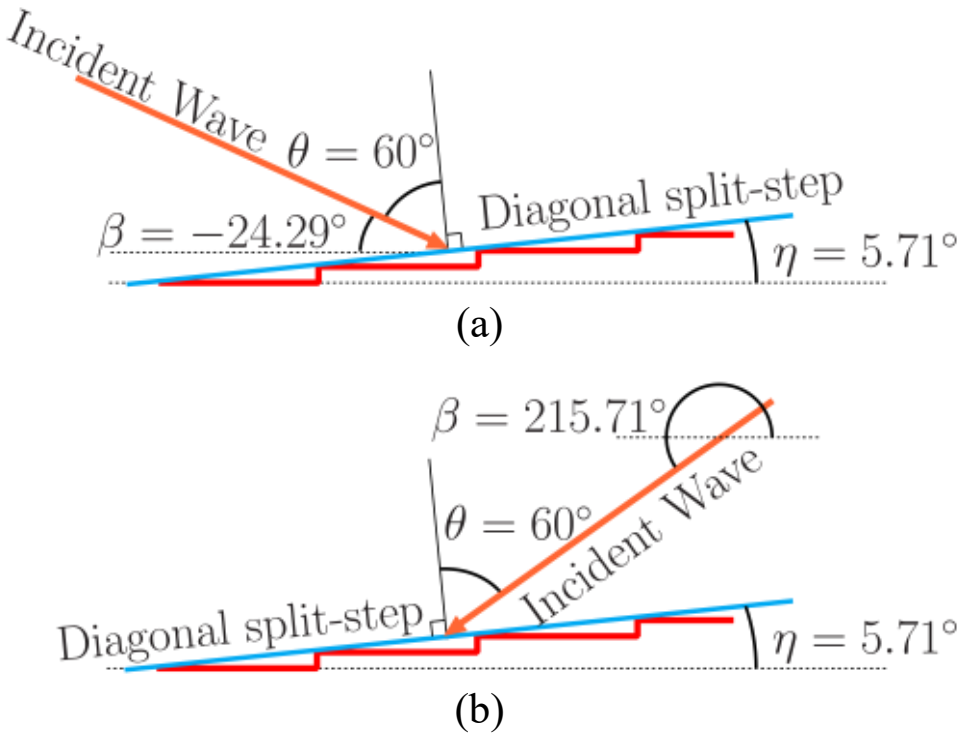

**Fig. 9.** Definition of a) ascending and b) descending stairs. The directions of the incident waves are $\beta$ = - 24.29° and $\beta$ = 215.71°, respectively.

The experiment with the descending stair was carried out with the same 10-cell steps stair as in section IV, with just the direction of the incident wave changed, i.e. $\beta$ = -24.29° replaced with $\beta$ = 215.71°. The results are plotted in Fig. 10, for the same cells 1 and 10 as in the ascending stair in Fig. 8.

Comparing Fig. 10 with Fig. 8, the results with the two stairs are roughly similar, except that the curves of cell 1 and cell 10 are permuted in accordance with the opposite propagation of the incident waves. As expected, with the standard Faraday law (generalization of (3)), the reflected waves of the descending stair (in red in Fig. 10) do not overlap with the incident waves, and the peak values in cell 1 and cell 10 have magnitudes that depart from 1 A/m. Inversely, with the modified Faraday law (9), the reflected waves in Fig. 10 perfectly overlap with the incident waves, and their peak values have magnitudes 1 A/m, there is no phase shift.

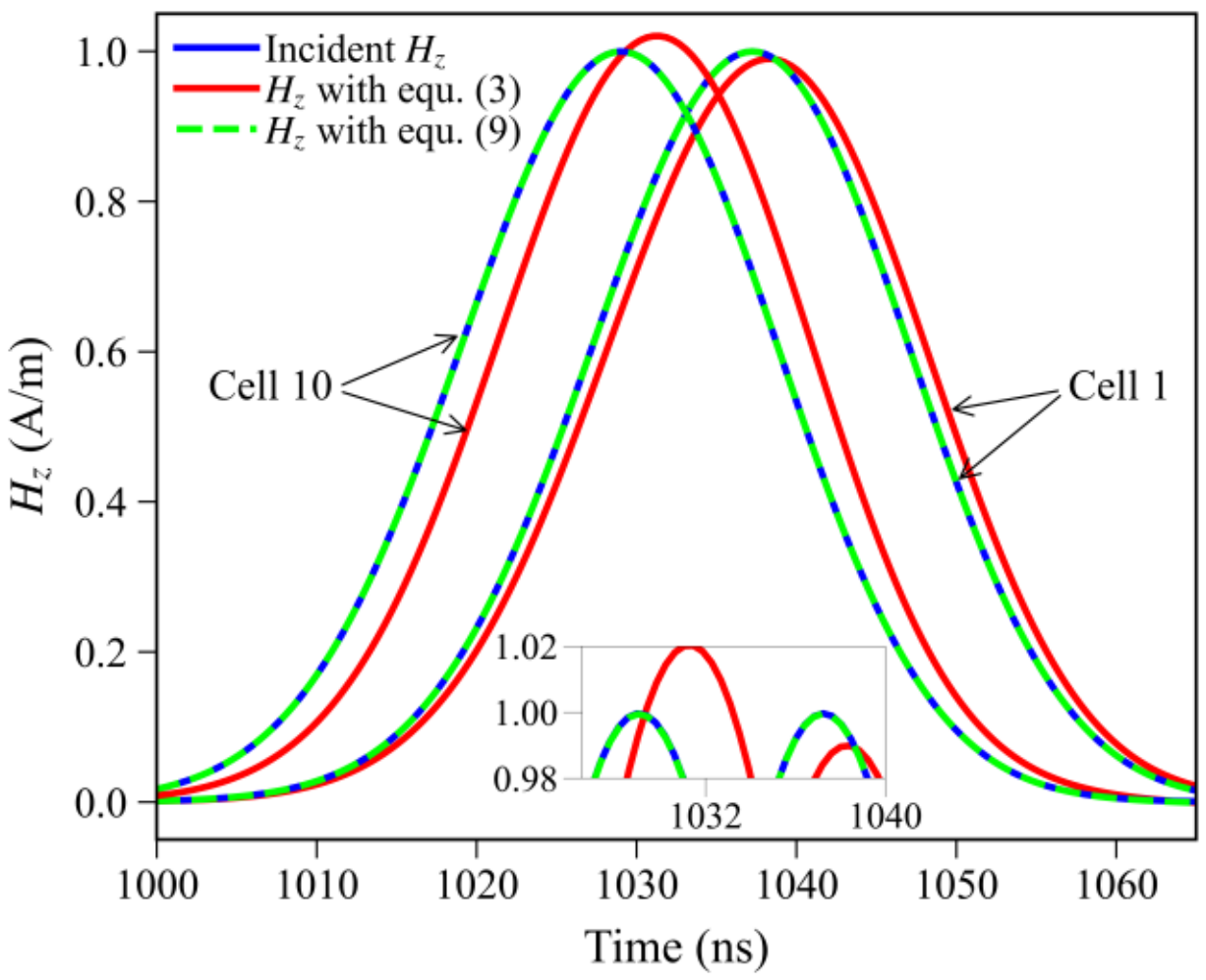

**Fig. 10.** Same experiment as in Fig. 8, but with a descending stair instead of an ascending stair (Fig. 9).

We note that the separation of the pulses in cell 1 and cell 10 are slightly different in Figs. 8 and 10. This can be easily explained. The separation between the times of arrival of the incident waves at two consecutive nodes of a step, is, without stair, $\Delta/c \cos\beta$. Adding the extra paths (10) and since from (11) we have $\delta_{n+1}$-$\delta_n$ = - $\Delta/N$, the separation of the consecutive reflected waves $st_{n,n+1}$ can be obtained as

$$st_{n,n+1} = \frac{\Delta}{c}\left[cos\beta - \frac{2}{N} cos\eta \; cos\theta\right] \tag{12}$$

Since $st_{n,n+1}$ does not depend on $n$, the separation between cell 1 and cell 10 is just $st_{1,10} = 9 \; st_{n,n+1}$. Using (12) with $\beta$ values in Fig. 9, we obtain separations 7.308 ns with the ascending stair, and -8.203 ns with the descending stair, that are in perfect agreement with the insets of Figs. 8 and 10. As a summary, the descending stair does not give rise to any spurious effect. This is closely related to the fact that using (9), the reflections are produced by the diagonal split-step.

## VI. A Cell-Merging Scheme for Time Steps up to the CFL Limit

In order to increase the time step, that was reduced to 0.58 CFL in the experiments reported in Figs. 8 and 10, the cells whose vacuum area $A_n$ is too small are merged with the cells located above them, which are entirely in vacuum (Fig. 11). This can be viewed as a simplified version of the enlarged cell technique [12], where the area needed by a small cell is borrowed from two or three neighbouring cells. The $H_z$ component of each merged cell is updated by applying Faraday's law over the union of the vacuum areas of the two cells and along the contour of this union. Since the vacuum area of the merged cell is much larger than that of the small cell, the coefficient of the $H_z$ update is reduced, and the time step can be increased. For $N$ = 10, merging the last 3 cells of each step allows the time step to be increased up to the CFL limit, i.e. $\Delta t$ = 0.7 ns with $\Delta x = \Delta y$ = 30 cm. More generally, the number of merged cells needed to ensure stability up to the CFL condition depends on $N$. For instance, merging only the last cell of the step is enough with $N$=3 or 4.

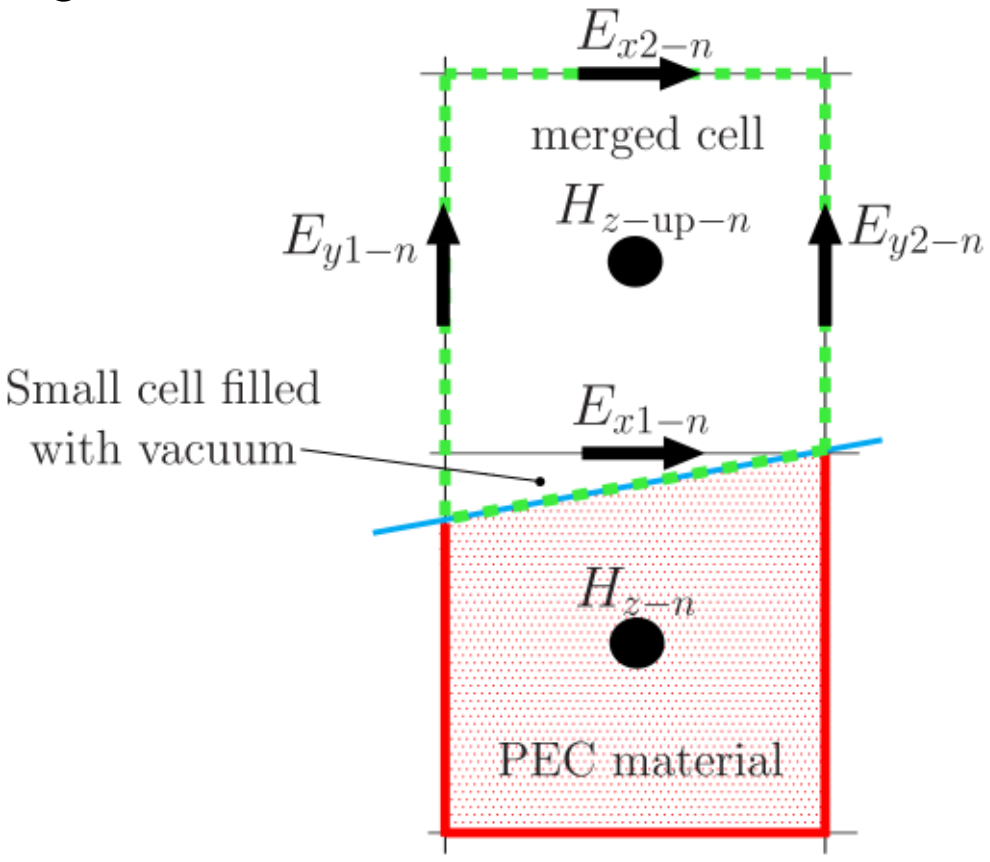

**Fig. 11.** Small cell $n$ of a step composed of $N$ cells. The small cell is merged with the full vacuum cell that surmounts it. For applying the Faraday law, the vertical segments of $E_y$ field of the small cell are assumed as equal to $E_{y1-n}$ and $E_{y2-n}$ in the upper cell.

A merged cell is depicted in Fig. 11. The $H_z$ component of the merged cell, let us denote it as $H_{z-m-n}$, is updated by applying Faraday’s law over the dashed green contour in Fig. 11. Then we assume that $H_{z-n} = H_{z-m-n}$ where $H_{z-n}$ is the $H_z$ node in the lower cell. For updating the value of $H_{z-up-n}$ in the upper cell, we tested two algorithms:

A) we assumed that $H_{z-up-n}$ equals $H_{z-stand}$ computed using the standard update in the upper cell, i.e. applying the Faraday law in the square cell, not in the merged cell.

B) we assumed that $H_{z-up-n}$ in the upper cell equals $H_{z-m-n}$ computed with the merged cell, i.e. $H_{z-up-n} = H_{z-m-n}$.

The two algorithms were tested with time steps such that $\Delta t$ = 0.99 CFL condition. The first one, option A, yields perfect results on the stair (reflected field overlaps the incident field at observation node), but late time instability arises after a few thousands of time steps. The second one, option B, yields a small shift between incident field and reflected field, but it is stable up to late times (we tested it for 500 000 steps). Additionally, in order to combine accuracy of option A and stability of option B, we tested a linear combination of the two values of $H_{z-up-n}$, i.e. of the two options:

$$H_{z-up-n} = a \; H_{z-m-n} + (1 - a) \; H_{z-stand} \tag{13}$$

where $a$ is in [0, 1]. With $a$ = 0, option A is used, with $a$ = 1, option B, and with any value in [0, 1] $H_{z-up-n}$ is a combination of $H_{z-m-n}$ with $H_{z-stand}$. With $a > 0.1$ the calculations are stable, provided that the FDTD domain is truncated by an absorbing boundary condition, which was a PML in our calculations. When the FDTD domain is closed by PEC walls, a late-time instability appears after thousands of time steps. The experiment reported in Fig.12 was performed with $a$ = 0.5. It shows that the phase shift of the reflected wave is quite small, if any, while no evidence of instability was observed. The insets on the rising edge and on the peak show that the reflected field coincides with the incident one, with only a marginal difference in amplitude. The envelope of $|H_z|$ keeps decreasing up to 500 000 time steps, by a factor of about 12 between time steps 20 000 and 500 000, which confirms that the combined update (13) is stable at late times.

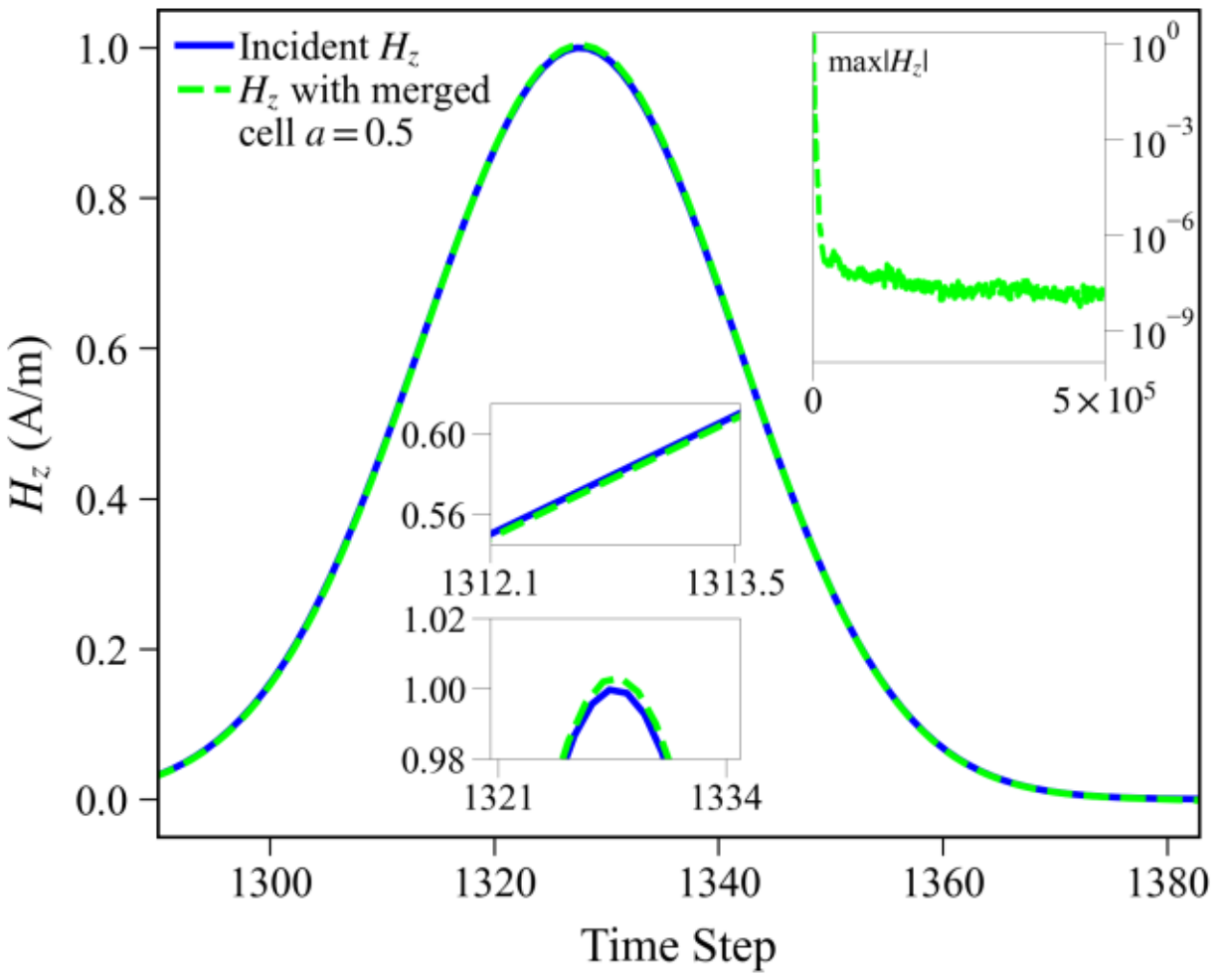

**Fig. 12.** $H_z$ at the observation node of cell 10 for oblique incidence at $\theta$ = 60°. The incident field (blue, solid) is time-shifted by the path difference (10), and the reflected field (green, dashed) is computed with the combined update (13) with $a$ = 0.5. The time step is $\Delta t$ = 0.7 ns and the main window spans 65 ns. The central insets show enlarged views of the rising edge (1 ns window) and of the peak (10 ns window). The right inset shows the envelope of $|H_z|$ (maximum over every 500 time steps) up to 500 000 time steps on a log scale.

Using as a reference the incident field $H_{inc}$ delayed by the propagation over the extra path (10), the accuracy of the reflected field $H_r$ was quantified 1/ with the relative L2 norm of the error, $\|H_r - H_{inc}\|_2 / \|H_{inc}\|_2$, 2/ with the relative error of the peak value, and 3/ with the residual time shift $\Delta\tau$, obtained by a least-squares fit of the delay between $H_r$ and $H_{inc}$. These quantities are reported in Table I for the 10-cell steps, with the standard update (3) generalized to $N = 10$ and the modified update (9) at the CFL factor 0.58 (Fig. 8), and with the cell-merging scheme and the combined update (13) with $a = 0.5$ at the CFL factor 0.99 (Fig. 12). The incident field used as a reference was computed with the same time step 0.99 CFL as the reflected field, since the numerical dispersion and the propagation speed in the FDTD grid depend on the time step. The three quantities were computed over the time windows of Figs. 8 and 12, truncated before the arrival of later waves not reflected by the inclined stair. A positive $\Delta\tau$ means that the reflected wave is delayed with respect to the reference, and a positive peak error means that its peak value is larger. With the standard update, the reflected wave is delayed in cell 1 and advanced in cell 10, as with the 2-cell steps in Section III, whereas the residual time shift is below 1 ps with (9) and about 0.02 ns with (13) in both cells.

TABLE I
RELATIVE L2 ERROR, RELATIVE PEAK ERROR AND RESIDUAL TIME SHIFT $\Delta\tau$ OF THE REFLECTED $H_z$ WITH 10-CELL STEPS AND $\theta = 60°$

| Cell | Update | CFL | L2 error (%) | Peak error (%) | $\Delta\tau$ (ns) |
|---|---|---|---|---|---|
| 1 | equ. (3) | 0.58 | 5.62 | −0.99 | +0.783 |
| | equ. (9) | | 0.02 | +0.02 | < 0.001 |
| | equ. (13), $a = 0.5$ | 0.99 | 0.16 | +0.07 | +0.021 |
| 10 | equ. (3) | 0.58 | 3.31 | +1.64 | −0.413 |
| | equ. (9) | | 0.01 | +0.01 | < 0.001 |
| | equ. (13), $a = 0.5$ | 0.99 | 0.33 | +0.34 | +0.023 |

## VII. OTHER STAIR INCLINATIONS

With the first method (Section II), in theory any inclination $\eta$ can be represented by choosing the space steps such that $\tan \eta = \Delta y/\Delta x$, but in applications it has limitations mentioned in section II. With the second method, which keeps $\Delta x = \Delta y$, the steps of the stair were stretched in Sections III to VI along the $x$-axis only, with $N$ cells. This configuration yields the inclinations $\eta = \arctan(1/N) \leq 45°$. The inclinations $\eta > 45°$ do not require a new formulation. By permuting the $x$ and $y$ coordinates, together with the $E_x$ and $E_y$ components in (9), the steps are stretched along the y-axis, which yields $\eta = \arctan(N)$. Other inclinations could be obtained with steps stretched along both axes, made of $N \times M$ cells, with a diagonal split-step within each step, which yields $\eta = \arctan(M/N)$. The study of this extension, especially whether or not it preserves the perfection of the mirror, with no time shift at the reflection, is left for future work.

## VIII. CONCLUSION

In paper [5], we showed that the phase shift of the waves reflected from a 2D TE staircase boundary inclined with angle 45° can be eliminated by a simple modification of the discretized Faraday law in the cells adjacent to the stair. The present paper shows that this is possible as well with other inclinations of the stair.

Two techniques were investigated. The first employs unequal FDTD grid spacings, allowing single-cell stair steps to represent an arbitrarily inclined boundary while preserving the modified Faraday update in [5] that eliminates the nonphysical reflection phase shift. This method has serious drawbacks if the desired inclination of the stair is either small or large, or if the stair is part of an object with constraints on the ratio of the space steps. The second method has the potential of being used in a larger set of applications. It retains equal grid spacing and relies on a modified Faraday law with diagonal PEC split-steps. Numerical experiments demonstrate that both approaches successfully remove the phase error caused by staircasing and ensure that the staircase behaves as a perfect optical mirror, without phase shift nor distortion of the reflected time domain waves. The investigations in the present paper are limited to 2D FDTD domains. Extension to 3D is envisaged. A first step could be the case where the incident wave strikes the staircased surface in such a way that the problem is close to a 2D problem.